\documentclass[10pt,a4paper,twocolumn]{article}
\usepackage[margin=21mm,columnsep=7mm]{geometry}
\usepackage{amsmath,amssymb,graphicx,xcolor,booktabs,tikz}
\newcommand{\ie}{\textit{i.e.}~}
\usepackage[super,sort&compress]{natbib}
\usepackage{orcidlink}
\usepackage{microtype}
\usepackage{caption}
\usepackage{placeins}
\usepackage{hyperref}
\usetikzlibrary{arrows.meta,decorations.markings}
\hypersetup{colorlinks=true,linkcolor=blue!45!black,citecolor=blue!45!black,urlcolor=blue!45!black}
\DeclareCaptionLabelSeparator{naturebar}{\space|\space}
\usepackage{eso-pic}

\begin{document}
\AddToShipoutPictureFG*{%
  \AtPageUpperLeft{%
    \put(
      \LenToUnit{\dimexpr\paperwidth-21mm\relax},
      \LenToUnit{-12mm}
    ){%
      \makebox[0pt][r]{\small IPPP/26/64}%
    }%
  }%
}
\raggedbottom
\twocolumn[{
\begin{center}
{\Large\bfseries A tensor is all you need: resolving quantum field theory to four loops and beyond\par}
\vspace{0.65em}
Steven Abel\,\orcidlink{0000-0003-1213-907X}$^{1}$,
Michael Spannowsky\,\orcidlink{0000-0002-8362-0576}$^{2,3}$ and
Simon Williams\,\orcidlink{0000-0001-8540-0780}$^{2,3,*}$\par
\vspace{0.45em}
{\small
$^1$Institute for Particle Physics Phenomenology, Durham University, Durham DH1 3LE, UK\par
$^2$Institute for Theoretical Physics, Campus S\"ud, Karlsruhe Institute of Technology, D-76128 Karlsruhe, Germany\par
$^3$Institute for Quantum Materials and Technologies, Karlsruhe Institute of Technology, Karlsruhe 76131, Germany\par
$^*$Correspondence: \href{mailto:simon.williams@kit.edu}{simon.williams@kit.edu}\par}
\end{center}
\vspace{0.3em}
\begin{minipage}{\textwidth}\bfseries
We present tensor networks as a remarkably precise laboratory for studying quantum field theory, both within and beyond the perturbative regime. At weak coupling, we demonstrate that Hamiltonian simulation of elastic scattering in bi-scalar theories can recover dynamical observables that we compare with perturbation theory up to four-loop order. At strong coupling we find close agreement with the Pad\'e approximant to better than a percent level, beyond the range where the fixed-order expansion remains reliable.

\end{minipage}
\vspace{1.4em}
}]
Radiative corrections describe how quantum fluctuations modify observable particle interactions. In weakly coupled regimes their computation is traditionally organised as a perturbative expansion in Feynman diagrams, with successive loop orders yielding increasingly precise predictions within the regime of validity of a generally asymptotic expansion. Direct Hamiltonian simulation using tensor networks offers a complementary approach that is non-perturbative: the interacting quantum state evolves without any kind of  truncation in loop or coupling order, with the  scattering information being extracted directly from its dynamics. Hamiltonian simulation therefore does not depend on the reliability of a finite-order perturbative expansion. Its accuracy is governed instead  by the numerical approximations, including the spatial discretisation, finite volume, representation of the local fields, retained entanglement and time-evolution scheme.

The Hamiltonian simulation approach has been explored in an extensive programme of tensor-network studies of quantum field theory~\cite{Banuls:2019bmf}. In one spatial dimension, matrix product states (MPS) allow one of the most straightforward implementations, representing the many-body wavefunction as a chain of local tensors, with the connecting bond dimensions controlling the retained entanglement~\cite{Schollwock:2011MPS}. These methods have enabled spectroscopy in Abelian and non-Abelian gauge theories~\cite{Banuls:2013SchwingerSpectrum,Banuls:2017SU2Basis}, informed proposals for quantum simulation of gauge fields~\cite{Rico2014TensorNetworks}, and provided information about thermal real-time correlators~\cite{Banuls:2020RealTimeThermalQFT}. Their application to dynamical phenomena includes string breaking~\cite{Pichler2016RealTime}, meson collisions~\cite{PhysRevD.104.114501, Belyansky:2024Collisions, PRXQuantum.5.040310}, and vacuum decay, including collision-induced transitions~\cite{Abel:2025pxa,Pavesic:2025nwm}.

Of particular relevance here, is the fact that scattering information can be obtained from both stationary MPS constructions of two-particle states and their $S$ matrices~\cite{Vanderstraeten:2014SMatrix}, and from real-time wave-packet collisions~\cite{Ingoldby:2025bdb, Abel:2025zxb}.  The latter have been used for example to extract elastic phases, time delays and inelastic production in Ising and scalar field theories~\cite{Jha:2025Scattering,AlSayegh:2026ScalarScattering}. Related hybrid qubit--qumode formulations have enabled quantitative studies of fermion--antifermion scattering and resonance dynamics in Yukawa theory, using tensor-network simulations to benchmark the proposed quantum evolution~\cite{Abel:2026gao,Araz:2026spn}. These works demonstrate that it is in principle possible to access strongly coupled dynamics, including regimes beyond the reach of perturbative descriptions~\cite{Jha:2025Scattering}.

Despite these developments, it remains to be established how precisely tensor-network simulations can resolve the radiative structure of quantum field theory. Perturbation theory provides a natural proving ground for this question at weak coupling, where its analytic expansion remains reliable. Being able to resolve successive radiative contributions in this perturbative regime  constitutes a stringent test of the precision attainable with tensor-network evolution. Here, we perform such a test in a coupled scalar field theory, comparing scattering phase shifts extracted from MPS Hamiltonian simulations with perturbative predictions up to four-loop order. This comparison proves the ability to capture small higher-order quantum effects. Moreover we extend the analysis to the strong coupling regime by comparing the dynamical phase shifts obtained with those predicted using Pad\'e approximants. This is a tried and tested method of modelling resummation, which in principle allows one to follow the theory deep into the non-perturbative regime. In all these settings, we will see that the MPS appears to provide results that match theoretical expectations with remarkable precision.

\subsection*{Radiative scalar scattering}

The theory we will consider in this work is that of two real scalar fields in $(1+1)$ dimensions, with continuum Hamiltonian
\begin{align}
H ~&=~ \int dx\,\Bigg\{
  \sum_{i=1}^{2}
  \left[
    \frac{1}{2}\pi_i^2
    +\frac{1}{2}\bigl(\partial_x\phi_i\bigr)^2\right. 
    \nonumber \\
    & \qquad\qquad\qquad \left. +~\frac{1}{2}m_{\phi_i}^2\phi_i^2
  \right]
  +\frac{\lambda}{4}\phi_1^2\phi_2^2
\Bigg\}
\,+\,H_{\rm ct}~,
\label{eq:two_scalar_hamiltonian}
\end{align}
where $\pi_i=\partial_0\phi_i$, we set $c=\hbar=1$, and where $H_{\rm ct}$ denotes the counter-terms associated with the chosen renormalisation prescription. In particular the mass-squared parameters $m_{\phi_1}$ and $m_{\phi_2}$ represent lattice parameters that must be fixed consistently in the numerical and perturbative calculations. 

\begin{figure}[tb]
\centering
\resizebox{0.97\linewidth}{!}{%
\begin{tikzpicture}[
  scale=0.78,
  line width=0.8pt,
  external/.style={dashed,blue},
  internal/.style={dashed,brown}
]
  \coordinate (L) at (0,0);
  \coordinate (R) at (2.8,0);

  \draw[external]
    (-1.5,1.05) node[left] {$\phi_1(p_1)$} -- (L);
  \draw[external]
    (-1.5,-1.05) node[left] {$\phi_1(p_2)$} -- (L);

  \draw[external]
    (R) -- (4.3,1.05) node[right] {$\phi_1(p_3)$};
  \draw[external]
    (R) -- (4.3,-1.05) node[right] {$\phi_1(p_4)$};

  \draw[internal]
    (L) .. controls (0.6,1.15) and (2.2,1.15) .. (R);
  \draw[internal]
    (L) .. controls (0.6,-1.15) and (2.2,-1.15) .. (R);

  \node[brown] at (1.4,1.12) {$\phi_2$};
  \node[brown] at (1.4,-1.12) {$\phi_2$};

  \fill (L) circle (1.7pt);
  \fill (R) circle (1.7pt);

  \node[left=5pt,yshift=1pt] at (L) {$-i\lambda$};
  \node[right=5pt,yshift=1pt] at (R) {$-i\lambda$};
\end{tikzpicture}}
\caption{Leading $s$-channel contribution to
$\phi_1\phi_1\to\phi_1\phi_1$ scattering. Each vertex arises from the
mixed quartic interaction $\lambda\phi_1^2\phi_2^2/4$.
The diagram has symmetry factor
$1/2$. The crossed $t$- and $u$-channel diagrams complete the
one-loop amplitude.}
\label{fig:scalar_loop_scattering}
\end{figure}
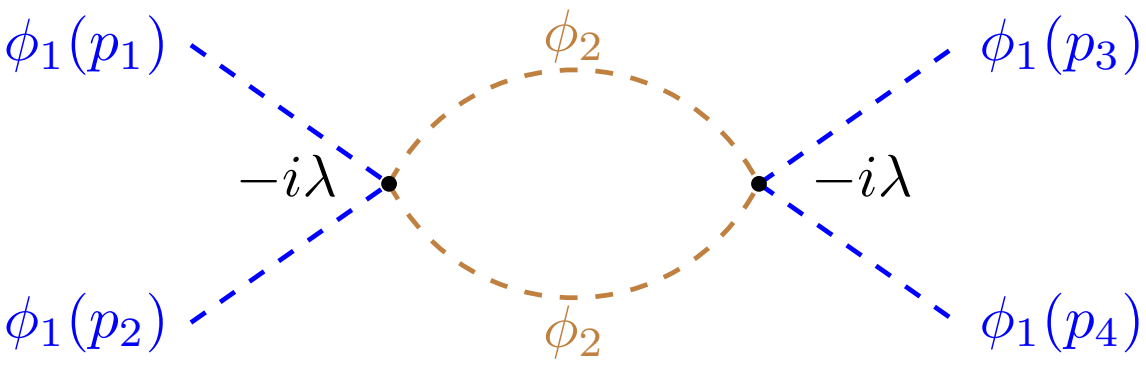

We will work in the unbroken phase, and will introduce no independent $\phi_1^4$ or $\phi_2^4$ interaction, however as we shall see such couplings will be induced radiatively. Indeed this model makes the radiative origin of an elastic interaction particularly transparent: the mixed quartic coupling permits $\phi_1\phi_1\to\phi_2\phi_2$ transitions at tree level, but the connected $\phi_1\phi_1\to\phi_1\phi_1$ amplitude first appears at one loop, through the Feynman diagram shown in Fig.~\ref{fig:scalar_loop_scattering}. The complete leading contribution contains the $s$, $t$ and $u$-channel bubbles in the usual way, where for much of this discussion it will be convenient to leave external-leg permutations implicit. Scattering of the first species thus directly probes fluctuations induced by the second, including at energies below the threshold for producing an on-shell $\phi_2$ pair.

\begin{figure*}[!htbp]
 \centering
 \begin{minipage}[t]{0.48\textwidth}
 \centering
 \includegraphics[width=\textwidth]{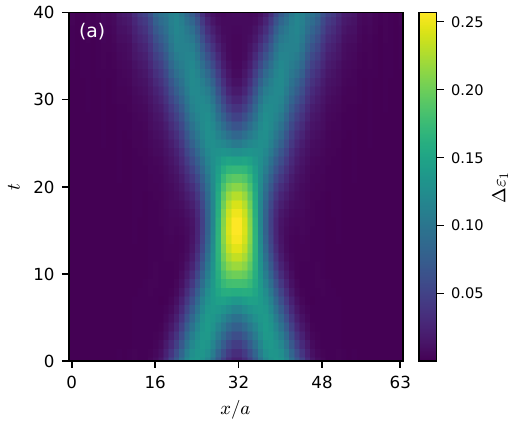}
 \end{minipage}
 \begin{minipage}[t]{0.48\textwidth}
 \centering
 \includegraphics[width=\textwidth]{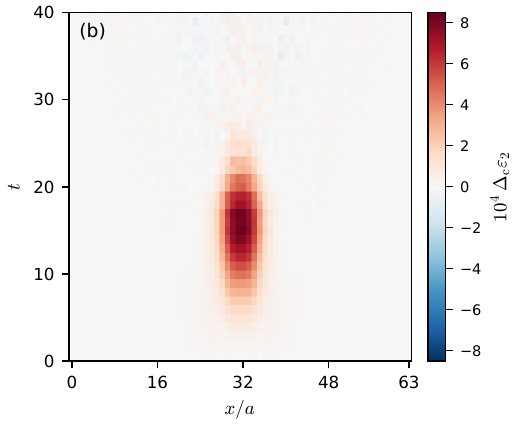}
 \end{minipage}
 \caption{A representative collision at $\lambda=2$, $N=64$, $a=1$, $m_{\phi_1}=1$, $m_{\phi_2}=1.5$, $d_1=d_2=6$, maximum bond dimension $\chi=100$ and $\Delta t=0.25$ in the TDVP, with the packet parameters specified in the text. (a) Vacuum-subtracted quadratic $\phi_1$ energy density $\Delta\varepsilon_1$. (b) The quadratic $\phi_2$ energy density $\Delta_{\rm c}\varepsilon_2$, plotted with a factor $10^4$; both signs are retained. The subtractions are defined in Eq.~\eqref{eq:method_energy_subtractions}.}
 \label{fig:method_collision}
\end{figure*}

\subsection*{From amplitudes to scattering phases}

By simple power-counting, in this theory the loop-expansion and coupling expansion are linked, with the perturbative expansion of this amplitude taking the form up to four loops of
\begin{equation}
\begin{aligned}
\mathcal M_{\phi_1\phi_1\to \phi_1\phi_1}
&~=~\lambda^{\,2}\mathcal A_1+\lambda^{\,3}\mathcal A_2
 +\lambda^{\,4}\mathcal A_3\\
&\quad+\lambda^{\,5}\mathcal A_4+\mathcal O(\lambda^{\,6})~,
\end{aligned}
\label{eq:loop_expansion}
\end{equation}
where $\mathcal A_\ell$ is the coefficient of the contribution at $\ell$ loops. In an energy range below the first inelastic threshold, \ie when 
\begin{equation}
    2m_{\phi_1} \, \lesssim\, 
    E\, \lesssim\, 
    {\rm Min}[2m_{\phi_2}, 4m_{\phi_1}] ~,
\end{equation} the
elastic $S$-matrix can be written as
\begin{equation} 
S_{\phi_1\phi_1\to \phi_1\phi_1}(E_{\rm cm} )\,~=~\,e^{2i\delta_{11}(E_{\rm cm} )}~.\end{equation} This phase shift of the $S$-matrix provides a sensitive observable for comparing the numerical evolution with the successive perturbative predictions.

The perturbative and tensor-network approaches probe observables of this kind very differently. Perturbation theory constructs the connected scattering amplitude $\mathcal M_{\phi_1\phi_1\to\phi_1\phi_1}$ from Feynman diagrams, organised by loop order. In contrast, the tensor-network calculation evolves an incoming two-particle state under the interacting Hamiltonian and determines its overlap with the corresponding outgoing scattering state. In the separated-packet elastic limit this yields the full elastic $S$-matrix element (including the contribution from free propagation), without separating the evolution into individual perturbative processes.

In the continuum, with standard relativistic normalisation, the two descriptions are related by
\begin{equation}
S_{\phi_1\phi_1\to\phi_1\phi_1}(s)
~=~
1+
\frac{i\mathcal M_{\phi_1\phi_1\to\phi_1\phi_1}(s)}
{2\sqrt{s(s-4m_{\phi_1}^{\,2})}}~,
\label{eq:S_amplitude_relation}
\end{equation}
where $s=E_{\rm cm}^2$ and $m_{\phi_1}$ is in principle the full physical one-particle mass. Thus, in this elastic regime, the phase shift is related to the amplitude as
\begin{equation}
\delta_{11}(s)
~=~
\frac{1}{2}\operatorname{Arg}
\left[
1+
\frac{i\mathcal M_{\phi_1\phi_1\to\phi_1\phi_1}(s)}
{2\sqrt{s(s-4m_{\phi_1}^{\,2})}}
\right]~.
\label{eq:phase_shift_from_amplitude}
\end{equation}
Below the first inelastic threshold, elastic unitarity trivially also requires $|S_{\phi_1\phi_1\to\phi_1\phi_1}|^2=1$, and  substituting Eq.~\eqref{eq:S_amplitude_relation} then constrains the absorptive part of the amplitude in terms of its squared modulus,  giving the content of the optical theorem, namely
\begin{equation}
\operatorname{Im}
\mathcal M_{\phi_1\phi_1\to\phi_1\phi_1}(s)
~=~
\frac{
\bigl|\mathcal M_{\phi_1\phi_1\to\phi_1\phi_1}(s)\bigr|^2
}{
4\sqrt{s(s-4m_{\phi_1}^{\,2})}
}
~,
\label{eq:elastic_optical_theorem}
\end{equation}
when specialised to a single elastic channel in $(1+1)$ dimensions.  A perturbative calculation must satisfy this relation order by order in the coupling.

These relations hold exactly for the full amplitude, with the phase extracted from the numerical evolution encoding the interference between free propagation and the connected scattering contribution, providing an order by order test of the evolution. 

The different roles played by unitarity illustrate the power of the Hamiltonian approach. In perturbation theory, the optical theorem relates contributions at different loop orders, and it is often used as  a non-trivial consistency check on their calculation. In tensor network Hamiltonian simulation by contrast, unitarity is already a property of the exact evolution (assuming it is done correctly), and the scattering phase is simply extracted from the evolved state directly. The relations between perturbative orders which are encoded by the optical theorem are therefore already implicit in the full evolution.

As laid out in the introduction, one of our primary tests will be to compare this phase with perturbative predictions up to four-loops. To this order there are many more diagrams that contribute to the elastic scattering. The distinct two- and three-loop diagrams are shown in Figs.~\ref{fig:scalar_two_loop_topologies} and~\ref{fig:scalar_three_loop_topologies} in Methods, respectively. At two-loops there is a single topology, modulo the usual swapping of external legs. At three-loops by contrast there are nine different amputated four-point diagrams, as in Fig.~\ref{fig:scalar_three_loop_topologies} with permutations of the external legs being implicit. The two-loop external-field correction also contributes at three-loop scattering order by dressing the leading one-loop amplitude, as illustrated in Fig.~\ref{fig:scalar_external_leg_three_loop}. This external-state correction is included in the perturbative comparison. Finally the four-loop diagrams are shown in Fig.~\ref{fig:scalar_four_loop_topologies} in Methods. The external-state corrections at this order are also included, although not drawn separately. 

For the numerical comparisons in this work, the perturbative contributions that these diagrams make to $\delta_{11}$ can be evaluated for a given $\lambda$ using standard perturbation theory methods for simpler loop integrals, accompanied by numerical integration over the loop momenta for more difficult ones, cross-checked against the optical theorem. Elastic threshold singularities are treated by contour deformation. We use established numerical integration and contour-deformation
methods~\cite{Trefethen:2014ECT,Freitas:2016sty,Capatti:2020ytd} to evaluate the perturbative contributions through four loops. 

\subsection*{Beyond perturbation theory}

As we will go beyond perturbation theory using simple Pad\'e approximants~\footnote{as opposed to the Pad\'e-Borel kind \cite{Ellis:1995jv,Serone:2018gjo}, which it turns out would not markedly change the conclusions in this study.}, let us briefly summarise the principles behind that approach~\cite{Baker_Graves-Morris_1996,Samuel:1992xd,Samuel:1995jc,Ellis:1995jv,Gardi:1996iq}. Pad\'e approximants are a method of extending  perturbative information to non-perturbatively large couplings. 

Consider the generic prediction for the scattering phase at four-loops, which following Eq.~\eqref{eq:loop_expansion} we write in the form
\begin{equation}
\delta_{11}^{(4)}(\lambda)
~=~
\lambda^2
\left(
c_1+c_2\lambda+c_3\lambda^2+c_4\lambda^3
\right)~,~
\label{eq:phase_four_loop_series}
\end{equation}
with the loop coefficients $c_\ell$ being determined as a function of fixed reference masses and possibly lattice spacing in the discretised theory.
A Pad\'e approximant represents this power series by a ratio of polynomials whose expansion reproduces the known coefficients to a given order, with the degrees of the numerator and denominator usually being denoted  $[L/M]$. In the present case factoring out the leading behaviour, we seek an approximant for
\begin{equation}
F(\lambda)~\equiv~\frac{\delta_{11}(\lambda)}{\lambda^2}
~=~
c_1+c_2\lambda+c_3\lambda^2+c_4\lambda^3
+\mathcal O(\lambda^4)~.
\label{eq:reduced_phase_series}
\end{equation}
The $[2/1]$ choice of approximant assumes the following ansatz:
\begin{align}
F_{[2/1]}(\lambda)
~&=~
\frac{p_0+p_1\lambda+p_2\lambda^2}
     {1+q_1\lambda}~,
     ~~\nonumber \\
\delta_{11}^{[2/1]}(\lambda)
&~=~
\lambda^2 F_{[2/1]}(\lambda)~.
\label{eq:pade_21_definition}
\end{align}
Requiring agreement with Eq.~\eqref{eq:reduced_phase_series} up to terms of order $\mathcal O(\lambda^3)$,  gives
\begin{align}
p_0 &~=~ c_1~, \nonumber\\
p_1 &~=~ c_2+q_1c_1~, \nonumber\\
p_2 &~=~ c_3+q_1c_2~, \nonumber\\
0   &~=~ c_4+q_1c_3~.
\label{eq:pade_21_matching}
\end{align}
Thus we have 
\begin{equation}
q_1~=~-\frac{c_4}{c_3}~,
\label{eq:pade_phase}
\end{equation}
and we infer divergent growth in the approximant where $\lambda$ approaches $ c_3/c_4$. The magic of the Pad\'e approximant is that a few perturbative coefficients can reveal an underlying rational structure, which in principle corresponds to the resummation of  infinitely many terms.  The effect of this construction can be seen particularly clearly by rewriting it as
\begin{equation}
\delta_{11}^{[2/1]}(\lambda)
~=~
\delta_{11}^{(4)}(\lambda)
~+~
\frac{c_4^2}{c_3}
\frac{\lambda^6}
     {1-(c_4/c_3)\lambda}~.
\label{eq:pade_inferred_remainder}
\end{equation}
In a na\"ive sense, the approximant simply reproduces the four-loop expansion, augmented by a particular divergence in $\lambda$. However, as will become clear in our study, the rational structure yields much more than this: it is a genuine continuation that can maintain a faithful description of the true physics long after perturbation theory has broken down. In this study we will focus on the $[2/1]$ approximant. The alternative $[1/2]$ approximant distributes the polynomial degrees differently, and we will have occasion to compare these two choices.

\subsection*{Scattering from weak to strong coupling}

\begin{figure}[t]
    \centering
\includegraphics[width=\columnwidth]{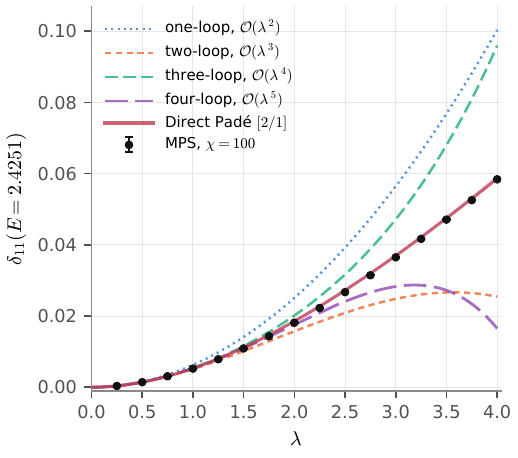}
    \caption{Packet-averaged elastic phase $\delta_{11}$ versus $\lambda$, for $N=64$, reference masses $m_{\phi_1}=1$ and $m_{\phi_2}=1.5$, local DVR dimensions $d_1=d_2=6$, MPS maximum bond dimension $\chi=100$, and TDVP time step $\Delta t=0.25$. Points show the mean over $32\leq t\leq40$; bars (in principle) show half its temporal range. Curves give the latticised perturbation theory up to four loops. The red line is the direct Pad\'e $[2/1]$ approximant to $\delta_{11}/\lambda^2$, multiplied by $\lambda^2$, constructed from four-loop input; shading shows the envelope to the $[1/2]$ approximant which is very tight, with only very mild preference  for the $[2/1]$ approximant. The energy $E=2.4251$ denotes the nominal central reference-lattice energy for packets with $k_0=\pm0.7$ and Gaussian width $\sigma=2.5$.}
    \label{fig:phase_coupling_borel}
\end{figure}

We now turn to the implementation and results. The model is implemented on a lattice of $N$ space points as described in detail in  Methods. To summarise, the more efficient structure for the MPS is to encode the scalars in an interleaved fashion, with two MPS nodes representing a single space lattice point. Each lattice node hosts a local Hilbert space for the fields, which is modelled by a truncated DVR basis.  Vacuum preparation can be performed by imaginary-time TEBD, while dynamical evolution may be performed by either TDVP or TEBD. 

For the principal coupling scans that we will present here,  we will use $N=64$ space points, $a=1$, reference masses $m_{\phi_1}=1$, $m_{\phi_2}=1.5$, local Hilbert space truncations of dimensions $d_1=d_2=6$ for the two fields, and maximum bond dimensions of  $\chi=100$. Two packets are prepared with  centres at $c_L=24$, $c_R=39$, with $k_L=-k_R=0.7$ and $\sigma=2.5$ in lattice-site units, and allowed to evolve. 
The nominal central energy is $E=2\sqrt{m_{\phi_1}^2+4\sin^2(k_La/2)/a^2}=2.4251$; note that the finite packet has an energy distribution, not this single energy. We also prepare and evolve the same wavepackets separately, in order to remove the interaction, and the vacuum. The values chosen for our scans are generic, and other choices would reveal the same physics that we will display explicitly here.

First, let us  visualise the collision. To do this we measure the quadratic energy density $\varepsilon_i(n,t)$ of each species, assigning half the gradient energy of a link to each endpoint. The quartic interaction energy is recorded separately. Vacuum-subtracted and collision-dependent signals are defined by
\begin{align}
 \Delta\varepsilon_i&~=~\varepsilon_i^{LR}-\varepsilon_i^{0}~,\nonumber\\
 \Delta_{\rm c}\varepsilon_i&~=~\varepsilon_i^{LR}
 -\varepsilon_i^L-\varepsilon_i^R+\varepsilon_i^0~,
\label{eq:method_energy_subtractions}
\end{align}
where we denote the four measured evolutions by $LR, L,R$ and $0$ indices. The second combination removes the response accompanying either isolated packet. Figure~\ref{fig:method_collision} shows the incident packets and the collision-dependent heavy-field response. Note that as we are below its production threshold, this $\phi_2$ energy signal describes virtual response and dressing.

Now let us turn to the phase $\delta_{11}$, extracted from such collisions using the manipulations of the tensor-network state that is described in the Methods material. Figure~\ref{fig:phase_coupling_borel} compares the packet-averaged elastic phases extracted from MPS evolution with successive perturbative predictions, and with a direct Pad\'e $[2/1]$ approximation to $\delta_{11}/\lambda^2$, constructed from the same four-loop input.

What is notable here is the typical behaviour of the consecutive perturbative approximations, which at large coupling oscillate about the  Pad\'e approximant. It is the latter that the phase extracted from the MPS evolution follows very closely, far into the strongly coupled regime (with perturbation theory clearly having broken down around $\lambda =3.5$, where the four-loop expression crosses over the three-loop one). At $\lambda=4$, the measured phase is $0.0584$, compared with $0.0586$ from direct $[2/1]$. The Pad\'e and MPS central values differ by about $0.35\%$ in other words. The alternative $[1/2]$ form of Pad\'e approximant gives $0.0598$. The bars in Fig.~\ref{fig:phase_coupling_borel} measure temporal variation at $\chi=100$, that is the tendency of the system to ``dephase'' at late times when the bond dimension is too small; this and other separate numerical sensitivity checks are described in Methods.

\begin{figure}[!t]
    \centering
    \includegraphics[width=\columnwidth]{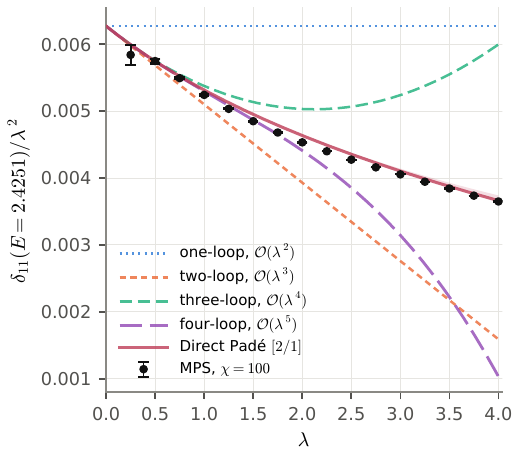}
    \caption{The rescaled phase in Fig.~\ref{fig:phase_coupling_borel}, with the same MPS central values and theoretical curves. Bars have half-width $\epsilon_\chi/\lambda^2$, where $\epsilon_\chi=9.1291\times10^{-6}$ is the absolute change in the late-time mean phase between matched $\chi=100$ and $120$ calculations at $\lambda=0.25$, $d=6$ and $\Delta t=0.125$. This common absolute phase error is used for all the coupling values, with  bars showing this dominant bond-dimension sensitivity, rather than the complete uncertainty budget. Shading shows the spread between the direct $[2/1]$ and $[1/2]$ Pad\'e approximants.}
    \label{fig:phase_coupling_rescaled}
\end{figure}

To focus on the perturbative regime, Fig.~\ref{fig:phase_coupling_rescaled} shows the same phase divided by $\lambda^2$, removing its leading coupling dependence and blowing up the small-$\lambda$ region. Here the error bars instead use the absolute shift between matched $\chi=100$ and $120$ runs at $\lambda=0.25$, transferred to the other values of the couplings as described in Methods. Here we can see that the phase closely follows the four-loop result, which as expected gives an accurately prediction in the small-$\lambda$  regime.

\section*{Conclusions}

We have studied scattering in a coupled scalar field theory using matrix product state tensor-networks, comparing the elastic phase with perturbative predictions from one up to four loops. The absence of a tree-level contribution makes this a particularly sensitive test: the scattering signal is generated entirely by quantum fluctuations,  first appearing at one-loop order in perturbation theory. The Hamiltonian evolution accurately resolves these effects.

Building on previous  studies of tensor-network scattering, this work emphasises the precision that can be achieved in resolving radiative contributions. Such results  can provide stringent numerical benchmarks for methods that extend perturbative information beyond its original range of validity. Here, the close agreement with a Pad\'e approximant constructed from the four-loop coefficients is a striking example. The tensor-network calculation supplies an independent comparison, against which the accuracy of this particular form of  continuation can be assessed. It would be interesting to compare the tensor network method with  other forms of continuation, and other kinds of non-perturbative approach.

It is notable that the largest remaining error in this study arose from the finite discretised local Hilbert space (\ie the dimensionality of the local qumode approximation), which is necessary in the tensor-network approach. Related further improvements therefore require control of the finite local Hilbert space, as well as the retained entanglement and time evolution. The qumode formulation is a natural stepping stone towards continuous-variable quantum computing~\cite{Marshall:2015CVQFT}, as developed in previous work~\cite{Abel:2024kuv, Abel:2025pxa}. An ideal possible future implementation would use the same lattice framework, but represent each local scalar degree of freedom directly by a bosonic/photonic mode, removing the explicit finite-dimensional cutoff used here. Such quantum computational implementations would instead require control of finite-energy resources, state preparation and gate errors. The resolving of radiative corrections therefore remains an interesting playground for both classical tensor networks and future quantum simulations.
    
 \subsection*{Acknowledgements}
S. A. Abel acknowledges support from STFC under Grant No. ST/X000745/1.

\FloatBarrier
\bibliographystyle{naturemag}
\bibliography{refs,methodology_tdvp}

\begin{thebibliography}{10}
\expandafter\ifx\csname url\endcsname\relax
  \def\url#1{\texttt{#1}}\fi
\expandafter\ifx\csname urlprefix\endcsname\relax\def\urlprefix{URL }\fi
\providecommand{\bibinfo}[2]{#2}
\providecommand{\eprint}[2][]{\url{#2}}

\bibitem{Banuls:2019bmf}
\bibinfo{author}{Ba{\~n}uls, M.~C.} \emph{et~al.}
\newblock \bibinfo{title}{{Simulating Lattice Gauge Theories within Quantum
  Technologies}}.
\newblock \emph{\bibinfo{journal}{Eur. Phys. J. D}}
  \textbf{\bibinfo{volume}{74}}, \bibinfo{pages}{165} (\bibinfo{year}{2020}).
\newblock \eprint{1911.00003}.

\bibitem{Schollwock:2011MPS}
\bibinfo{author}{Schollw{\"o}ck, U.}
\newblock \bibinfo{title}{{The density-matrix renormalization group in the age
  of matrix product states}}.
\newblock \emph{\bibinfo{journal}{Annals Phys.}}
  \textbf{\bibinfo{volume}{326}}, \bibinfo{pages}{96--192}
  (\bibinfo{year}{2011}).
\newblock \eprint{1008.3477}.

\bibitem{Banuls:2013SchwingerSpectrum}
\bibinfo{author}{Ba{\~n}uls, M.~C.}, \bibinfo{author}{Cichy, K.},
  \bibinfo{author}{Cirac, J.~I.} \& \bibinfo{author}{Jansen, K.}
\newblock \bibinfo{title}{{The mass spectrum of the Schwinger model with matrix
  product states}}.
\newblock \emph{\bibinfo{journal}{JHEP}} \textbf{\bibinfo{volume}{11}},
  \bibinfo{pages}{158} (\bibinfo{year}{2013}).
\newblock \eprint{1305.3765}.

\bibitem{Banuls:2017SU2Basis}
\bibinfo{author}{Ba{\~n}uls, M.~C.}, \bibinfo{author}{Cichy, K.},
  \bibinfo{author}{Cirac, J.~I.}, \bibinfo{author}{Jansen, K.} \&
  \bibinfo{author}{K{\"u}hn, S.}
\newblock \bibinfo{title}{{Efficient Basis Formulation for (1+1)-Dimensional
  SU(2) Lattice Gauge Theory: Spectral Calculations with Matrix Product
  States}}.
\newblock \emph{\bibinfo{journal}{Phys. Rev. X}} \textbf{\bibinfo{volume}{7}},
  \bibinfo{pages}{041046} (\bibinfo{year}{2017}).
\newblock \eprint{1707.06434}.

\bibitem{Rico2014TensorNetworks}
\bibinfo{author}{Rico, E.}, \bibinfo{author}{Pichler, T.},
  \bibinfo{author}{Dalmonte, M.}, \bibinfo{author}{Zoller, P.} \&
  \bibinfo{author}{Montangero, S.}
\newblock \bibinfo{title}{Tensor networks for lattice gauge theories and atomic
  quantum simulation}.
\newblock \emph{\bibinfo{journal}{Phys. Rev. Lett.}}
  \textbf{\bibinfo{volume}{112}}, \bibinfo{pages}{201601}
  (\bibinfo{year}{2014}).
\newblock \eprint{1312.3127}.

\bibitem{Banuls:2020RealTimeThermalQFT}
\bibinfo{author}{Ba{\~n}uls, M.~C.}, \bibinfo{author}{Heller, M.~P.},
  \bibinfo{author}{Jansen, K.}, \bibinfo{author}{Knaute, J.} \&
  \bibinfo{author}{Svensson, V.}
\newblock \bibinfo{title}{{From spin chains to real-time thermal field theory
  using tensor networks}}.
\newblock \emph{\bibinfo{journal}{Phys. Rev. Research}}
  \textbf{\bibinfo{volume}{2}}, \bibinfo{pages}{033301} (\bibinfo{year}{2020}).
\newblock \eprint{1912.08836}.

\bibitem{Pichler2016RealTime}
\bibinfo{author}{Pichler, T.}, \bibinfo{author}{Dalmonte, M.},
  \bibinfo{author}{Rico, E.}, \bibinfo{author}{Zoller, P.} \&
  \bibinfo{author}{Montangero, S.}
\newblock \bibinfo{title}{Real-time dynamics in {U(1)} lattice gauge theories
  with tensor networks}.
\newblock \emph{\bibinfo{journal}{Phys. Rev. X}} \textbf{\bibinfo{volume}{6}},
  \bibinfo{pages}{011023} (\bibinfo{year}{2016}).
\newblock \eprint{1505.04440}.

\bibitem{PhysRevD.104.114501}
\bibinfo{author}{Rigobello, M.}, \bibinfo{author}{Notarnicola, S.},
  \bibinfo{author}{Magnifico, G.} \& \bibinfo{author}{Montangero, S.}
\newblock \bibinfo{title}{Entanglement generation in $(1+1)\mathrm{D}$ qed
  scattering processes}.
\newblock \emph{\bibinfo{journal}{Phys. Rev. D}}
  \textbf{\bibinfo{volume}{104}}, \bibinfo{pages}{114501}
  (\bibinfo{year}{2021}).
\newblock \urlprefix\url{https://link.aps.org/doi/10.1103/PhysRevD.104.114501}.

\bibitem{Belyansky:2024Collisions}
\bibinfo{author}{Belyansky, R.} \emph{et~al.}
\newblock \bibinfo{title}{{High-Energy Collision of Quarks and Mesons in the
  Schwinger Model: From Tensor Networks to Circuit QED}}.
\newblock \emph{\bibinfo{journal}{Phys. Rev. Lett.}}
  \textbf{\bibinfo{volume}{132}}, \bibinfo{pages}{091903}
  (\bibinfo{year}{2024}).
\newblock \eprint{2307.02522}.

\bibitem{PRXQuantum.5.040310}
\bibinfo{author}{Su, G.-X.}, \bibinfo{author}{Osborne, J.~J.} \&
  \bibinfo{author}{Halimeh, J.~C.}
\newblock \bibinfo{title}{Cold-atom particle collider}.
\newblock \emph{\bibinfo{journal}{PRX Quantum}} \textbf{\bibinfo{volume}{5}},
  \bibinfo{pages}{040310} (\bibinfo{year}{2024}).
\newblock \urlprefix\url{https://link.aps.org/doi/10.1103/PRXQuantum.5.040310}.

\bibitem{Abel:2025pxa}
\bibinfo{author}{Abel, S.}, \bibinfo{author}{Spannowsky, M.} \&
  \bibinfo{author}{Williams, S.}
\newblock \bibinfo{title}{{Qumode Tensor Networks for False Vacuum Decay in
  Quantum Field Theory}} (\bibinfo{year}{2025}).
\newblock \eprint{2506.17388}.

\bibitem{Pavesic:2025nwm}
\bibinfo{author}{Pave{\v{s}}i{\'c}, L.}, \bibinfo{author}{Di~Liberto, M.} \&
  \bibinfo{author}{Montangero, S.}
\newblock \bibinfo{title}{{Scattering and induced false vacuum decay in the
  two-dimensional quantum Ising model}}.
\newblock \emph{\bibinfo{journal}{Nature Commun.}}
  \textbf{\bibinfo{volume}{17}}, \bibinfo{pages}{6576} (\bibinfo{year}{2026}).
\newblock \eprint{2509.02702}.

\bibitem{Vanderstraeten:2014SMatrix}
\bibinfo{author}{Vanderstraeten, L.}, \bibinfo{author}{Haegeman, J.},
  \bibinfo{author}{Osborne, T.~J.} \& \bibinfo{author}{Verstraete, F.}
\newblock \bibinfo{title}{$s$ matrix from matrix product states}.
\newblock \emph{\bibinfo{journal}{Phys. Rev. Lett.}}
  \textbf{\bibinfo{volume}{112}}, \bibinfo{pages}{257202}
  (\bibinfo{year}{2014}).
\newblock \eprint{1312.6793}.

\bibitem{Ingoldby:2025bdb}
\bibinfo{author}{Ingoldby, J.}, \bibinfo{author}{Spannowsky, M.},
  \bibinfo{author}{Sypchenko, T.}, \bibinfo{author}{Williams, S.} \&
  \bibinfo{author}{Wingate, M.}
\newblock \bibinfo{title}{{Real-Time Scattering on Quantum Computers via
  Hamiltonian Truncation}}  (\bibinfo{year}{2025}).
\newblock \eprint{2505.03878}.

\bibitem{Abel:2025zxb}
\bibinfo{author}{Abel, S.}, \bibinfo{author}{Spannowsky, M.} \&
  \bibinfo{author}{Williams, S.}
\newblock \bibinfo{title}{{Real-time scattering processes with
  continuous-variable quantum computers}}.
\newblock \emph{\bibinfo{journal}{Phys. Rev. A}}
  \textbf{\bibinfo{volume}{112}}, \bibinfo{pages}{012614}
  (\bibinfo{year}{2025}).
\newblock \eprint{2502.01767}.

\bibitem{Jha:2025Scattering}
\bibinfo{author}{Jha, R.~G.}, \bibinfo{author}{Milsted, A.},
  \bibinfo{author}{Neuenfeld, D.}, \bibinfo{author}{Preskill, J.} \&
  \bibinfo{author}{Vieira, P.}
\newblock \bibinfo{title}{Real-time scattering in ising field theory using
  matrix product states}.
\newblock \emph{\bibinfo{journal}{Phys. Rev. Research}}
  \textbf{\bibinfo{volume}{7}}, \bibinfo{pages}{023266} (\bibinfo{year}{2025}).
\newblock \eprint{2411.13645}.

\bibitem{AlSayegh:2026ScalarScattering}
\bibinfo{author}{Al~Sayegh, B.} \& \bibinfo{author}{Chemissany, W.}
\newblock \bibinfo{title}{Real-time scattering in {$\varphi^4$} theory using
  matrix product states}.
\newblock \emph{\bibinfo{journal}{Phys. Rev. Research}}
  \textbf{\bibinfo{volume}{8}}, \bibinfo{pages}{023110} (\bibinfo{year}{2026}).

\bibitem{Abel:2026gao}
\bibinfo{author}{Abel, S.}, \bibinfo{author}{Spannowsky, M.} \&
  \bibinfo{author}{Williams, S.}
\newblock \bibinfo{title}{{Fermion Scattering on Quantum Computers}}
  (\bibinfo{year}{2026}).
\newblock \eprint{2610.32882}.

\bibitem{Araz:2026spn}
\bibinfo{author}{Araz, J.~Y.}, \bibinfo{author}{Forshaw, J.} \&
  \bibinfo{author}{Jenkinson, R.}
\newblock \bibinfo{title}{{Quantum simulation of real-time Yukawa dynamics with
  qubits and qumodes}}  (\bibinfo{year}{2026}).
\newblock \eprint{2611.00201}.

\bibitem{Trefethen:2014ECT}
\bibinfo{author}{Trefethen, L.~N.} \& \bibinfo{author}{Weideman, J. A.~C.}
\newblock \bibinfo{title}{{The Exponentially Convergent Trapezoidal Rule}}.
\newblock \emph{\bibinfo{journal}{SIAM Rev.}} \textbf{\bibinfo{volume}{56}},
  \bibinfo{pages}{385--458} (\bibinfo{year}{2014}).

\bibitem{Freitas:2016sty}
\bibinfo{author}{Freitas, A.}
\newblock \bibinfo{title}{{Numerical multi-loop integrals and applications}}.
\newblock \emph{\bibinfo{journal}{Prog. Part. Nucl. Phys.}}
  \textbf{\bibinfo{volume}{90}}, \bibinfo{pages}{201--240}
  (\bibinfo{year}{2016}).
\newblock \eprint{1604.00406}.

\bibitem{Capatti:2020ytd}
\bibinfo{author}{Capatti, Z.}, \bibinfo{author}{Hirschi, V.},
  \bibinfo{author}{Kermanschah, D.}, \bibinfo{author}{Pelloni, A.} \&
  \bibinfo{author}{Ruijl, B.}
\newblock \bibinfo{title}{{Manifestly Causal Loop-Tree Duality}}
  (\bibinfo{year}{2020}).
\newblock \eprint{2009.05509}.

\bibitem{Ellis:1995jv}
\bibinfo{author}{Ellis, J.~R.}, \bibinfo{author}{Gardi, E.},
  \bibinfo{author}{Karliner, M.} \& \bibinfo{author}{Samuel, M.~A.}
\newblock \bibinfo{title}{{Pade approximants, Borel transforms and renormalons:
  The Bjorken sum rule as a case study}}.
\newblock \emph{\bibinfo{journal}{Phys. Lett. B}}
  \textbf{\bibinfo{volume}{366}}, \bibinfo{pages}{268--275}
  (\bibinfo{year}{1996}).
\newblock \eprint{hep-ph/9509312}.

\bibitem{Serone:2018gjo}
\bibinfo{author}{Serone, M.}, \bibinfo{author}{Spada, G.} \&
  \bibinfo{author}{Villadoro, G.}
\newblock \bibinfo{title}{{$\lambda \phi^4$ Theory I: The Symmetric Phase
  Beyond NNNNNNNNLO}}.
\newblock \emph{\bibinfo{journal}{JHEP}} \textbf{\bibinfo{volume}{08}},
  \bibinfo{pages}{148} (\bibinfo{year}{2018}).
\newblock \eprint{1805.05882}.

\bibitem{Baker_Graves-Morris_1996}
\bibinfo{author}{Baker, G.~A.} \& \bibinfo{author}{Graves-Morris, P.}
\newblock \emph{\bibinfo{title}{Convergence theory}},
  \bibinfo{pages}{276–334}.
\newblock Encyclopedia of Mathematics and its Applications
  (\bibinfo{publisher}{Cambridge University Press}, \bibinfo{year}{1996}).

\bibitem{Samuel:1992xd}
\bibinfo{author}{Samuel, M.~A.}, \bibinfo{author}{Li, G.} \&
  \bibinfo{author}{Steinfelds, E.}
\newblock \bibinfo{title}{{Estimating perturbative coefficients in quantum
  field theory using Pade approximants}}.
\newblock \emph{\bibinfo{journal}{Phys. Rev. D}} \textbf{\bibinfo{volume}{48}},
  \bibinfo{pages}{869--872} (\bibinfo{year}{1993}).

\bibitem{Samuel:1995jc}
\bibinfo{author}{Samuel, M.~A.}, \bibinfo{author}{Ellis, J.~R.} \&
  \bibinfo{author}{Karliner, M.}
\newblock \bibinfo{title}{{Comparison of the Pade approximation method to
  perturbative QCD calculations}}.
\newblock \emph{\bibinfo{journal}{Phys. Rev. Lett.}}
  \textbf{\bibinfo{volume}{74}}, \bibinfo{pages}{4380--4383}
  (\bibinfo{year}{1995}).
\newblock \eprint{hep-ph/9503411}.

\bibitem{Gardi:1996iq}
\bibinfo{author}{Gardi, E.}
\newblock \bibinfo{title}{{Why Pade approximants reduce the renormalization
  scale dependence in QFT?}}
\newblock \emph{\bibinfo{journal}{Phys. Rev. D}} \textbf{\bibinfo{volume}{56}},
  \bibinfo{pages}{68--79} (\bibinfo{year}{1997}).
\newblock \eprint{hep-ph/9611453}.

\bibitem{Marshall:2015CVQFT}
\bibinfo{author}{Marshall, K.}, \bibinfo{author}{Pooser, R.},
  \bibinfo{author}{Siopsis, G.} \& \bibinfo{author}{Weedbrook, C.}
\newblock \bibinfo{title}{{Quantum simulation of quantum field theory using
  continuous variables}}.
\newblock \emph{\bibinfo{journal}{Phys. Rev. A}} \textbf{\bibinfo{volume}{92}},
  \bibinfo{pages}{063825} (\bibinfo{year}{2015}).
\newblock \eprint{1503.08121}.

\bibitem{Abel:2024kuv}
\bibinfo{author}{Abel, S.}, \bibinfo{author}{Spannowsky, M.} \&
  \bibinfo{author}{Williams, S.}
\newblock \bibinfo{title}{{Simulating quantum field theories on
  continuous-variable quantum computers}}.
\newblock \emph{\bibinfo{journal}{Phys. Rev. A}}
  \textbf{\bibinfo{volume}{110}}, \bibinfo{pages}{012607}
  (\bibinfo{year}{2024}).
\newblock \eprint{2403.10619}.

\bibitem{Light:1985DVR}
\bibinfo{author}{Light, J.~C.}, \bibinfo{author}{Hamilton, I.~P.} \&
  \bibinfo{author}{Lill, J.~V.}
\newblock \bibinfo{title}{Generalized discrete variable approximation in
  quantum mechanics}.
\newblock \emph{\bibinfo{journal}{J. Chem. Phys.}}
  \textbf{\bibinfo{volume}{82}}, \bibinfo{pages}{1400--1409}
  (\bibinfo{year}{1985}).

\bibitem{Abel:2026gyu}
\bibinfo{author}{Abel, S.}
\newblock \bibinfo{title}{{When renormalisation remembers: UV/IR mixing as an
  entanglement bridge}}.
\newblock \emph{\bibinfo{journal}{JHEP}} \textbf{\bibinfo{volume}{10}},
  \bibinfo{pages}{025} (\bibinfo{year}{2026}).
\newblock \eprint{2606.17147}.

\bibitem{Vidal:2004TEBD}
\bibinfo{author}{Vidal, G.}
\newblock \bibinfo{title}{{Efficient Simulation of One-Dimensional Quantum
  Many-Body Systems}}.
\newblock \emph{\bibinfo{journal}{Phys. Rev. Lett.}}
  \textbf{\bibinfo{volume}{93}}, \bibinfo{pages}{040502}
  (\bibinfo{year}{2004}).
\newblock \eprint{quant-ph/0310089}.

\bibitem{Haegeman:2015ezw}
\bibinfo{author}{Haegeman, J.}, \bibinfo{author}{Lubich, C.},
  \bibinfo{author}{Oseledets, I.}, \bibinfo{author}{Vandereycken, B.} \&
  \bibinfo{author}{Verstraete, F.}
\newblock \bibinfo{title}{Unifying time evolution and optimization with matrix
  product states}.
\newblock \emph{\bibinfo{journal}{Phys. Rev. B}} \textbf{\bibinfo{volume}{94}},
  \bibinfo{pages}{165116} (\bibinfo{year}{2016}).
\newblock \eprint{1408.5056}.

\bibitem{Park1986Lanczos}
\bibinfo{author}{Park, T.~J.} \& \bibinfo{author}{Light, J.~C.}
\newblock \bibinfo{title}{Unitary quantum time evolution by iterative {Lanczos}
  reduction}.
\newblock \emph{\bibinfo{journal}{J. Chem. Phys.}}
  \textbf{\bibinfo{volume}{85}}, \bibinfo{pages}{5870--5876}
  (\bibinfo{year}{1986}).

\bibitem{Hochbruck1997Krylov}
\bibinfo{author}{Hochbruck, M.} \& \bibinfo{author}{Lubich, C.}
\newblock \bibinfo{title}{On {Krylov} subspace approximations to the matrix
  exponential operator}.
\newblock \emph{\bibinfo{journal}{SIAM J. Numer. Anal.}}
  \textbf{\bibinfo{volume}{34}}, \bibinfo{pages}{1911--1925}
  (\bibinfo{year}{1997}).

\bibitem{Trotter:1959ytf}
\bibinfo{author}{Trotter, H.~F.}
\newblock \bibinfo{title}{{On the product of semi-groups of operators}}.
\newblock \emph{\bibinfo{journal}{Proc. Am. Math. Soc.}}
  \textbf{\bibinfo{volume}{10}}, \bibinfo{pages}{545--551}
  (\bibinfo{year}{1959}).

\bibitem{10.1063/1.526596}
\bibinfo{author}{Suzuki, M.}
\newblock \bibinfo{title}{Decomposition formulas of exponential operators and
  lie exponentials with some applications to quantum mechanics and statistical
  physics}.
\newblock \emph{\bibinfo{journal}{Journal of Mathematical Physics}}
  \textbf{\bibinfo{volume}{26}}, \bibinfo{pages}{601--612}
  (\bibinfo{year}{1985}).
\newblock \urlprefix\url{https://doi.org/10.1063/1.526596}.
\newblock
  \eprint{https://pubs.aip.org/aip/jmp/article-pdf/26/4/601/19120226/601\_1\_online.pdf}.

\end{thebibliography}
\clearpage
\section*{Methods}

We here describe the Hamiltonian encoding, state preparation and real-time measurement used in the tensor-network
calculation. We actually use two encoding and evolution methods in order to cross-check results. We first describe the method that was used to produce the results and figures that we present in the main body. We will also describe a second method that produces the exact same results.

\subsection*{Spatial lattice and local field encoding}

We discretise space into $N$ cells with spacing $a$ and open boundaries. With $x_n=na$, the scalar field is identified with the local quadrature variable as $q_{i,n}=\sqrt{a}\,\phi_i(x_n)$ and $p_{i,n}=\sqrt{a}\,\pi_i(x_n)$, so that before local truncation we have the usual canonical quantisation relation,  $[q_{i,n},p_{j,m}]=i\delta_{ij}\delta_{nm}$. The lattice Hamiltonian is
\begin{align}
H_a ~=~{}&\frac12\sum_{i=1}^2\sum_{n=0}^{N-1}
 \left[p_{i,n}^2+(m_{\phi_i}^2+\Delta m_i^2)q_{i,n}^2\right]
 \nonumber\\
&~+~\frac{1}{2a^2}\sum_{i=1}^2\sum_{n=0}^{N-2}
 (q_{i,n+1}-q_{i,n})^2 \nonumber\\
&~+~\frac{\lambda}{4a}\sum_{n=0}^{N-1}
 (q_{1,n}^2-C_{1,n})(q_{2,n}^2-C_{2,n})~,
\label{eq:method_lattice_H}
\end{align}
where $m_{\phi_i}$ refers to the mass in the reference free theory. The finite shifts $\Delta m_i^2$ are zero in the reference-mass scheme used for the results below; the reference masses are not assumed to equal the interacting pole masses. Normal ordering is implemented using $C_{i,n}=\langle q_{i,n}^2\rangle_0$, evaluated in the untruncated free open-chain vacuum. Collectively, these terms relate to $H_{\rm ct}$ in the continuum theory in Eq.~\eqref{eq:two_scalar_hamiltonian}. If $V_i$ diagonalises the free force-matrix, with normal-mode frequencies $\omega_{i,\alpha}$, then
\begin{equation}
C_{i,n}~=~\sum_\alpha\frac{(V_i)_{n\alpha}^2}{2\omega_{i,\alpha}}~.
\label{eq:method_covariance}
\end{equation}
Note that this subtraction removes the reference-vacuum tadpoles, but does not prevent the physical dressing of an excitation or the virtual response of the second field during a collision.

Each local coordinate is represented by an oscillator, which will be described in a DVR basis~\cite{Light:1985DVR}. That is, for species $i$, we retain the lowest $d_i$ states of an auxiliary harmonic oscillator at each of the nodes, and diagonalise the coordinate $q$ matrix within that space (see \cite{Abel:2026gyu} for more details). The resulting eigenvalues are the DVR nodes and its eigenvectors define the rotation from oscillator states to coordinate states. We choose the auxiliary frequency of the DVR bases to match the central free-vacuum. Thus scalars of different masses  give different local DVR bases.  Coordinate powers are evaluated directly on the nodes: $q_i^2=\operatorname{diag}(q_{i,s}^2)=q_iq_i$. Consequently, the mass, gradient and mixed quartic potentials are diagonal in the coordinate basis, leading to much greater efficiency (albeit at the expense of mild truncation errors). For the kinetic term we rotate the oscillator-space projection of $p_i^2$; we do not square the truncated momentum matrix, which would change its upper-boundary matrix element.

We order the MPS sites for the scalars in an interleaved order, namely $(\phi_{1,0},\phi_{2,0},\phi_{1,1},\phi_{2,1},\ldots)$. There are thus $2N$ tensors of local dimensions $d_1,d_2$, rather than $N$ tensors of dimension $d_1d_2$. The mixed interaction couples adjacent tensors and the same-species gradient couples next-to-nearest neighbours in this ordering. The state takes the form
\begin{equation}
 |\Psi\rangle=\sum_{s_1,\ldots,s_{2N}}
 A_1^{s_1}\cdots A_{2N}^{s_{2N}}|s_1\cdots s_{2N}\rangle,
\end{equation}
with open-end bond dimension one, and internal bond dimensions bounded by a maximum value we denote by $\chi$~\cite{Schollwock:2011MPS}. 

\subsection*{Vacuum and incoming wave packets}

The interacting vacuum is approximated by normalised imaginary-time projection, $|\Omega_\lambda\rangle\propto \lim_{\tau\to\infty}e^{-\tau H_a}|\Omega_{\rm seed}\rangle$. We implement this projection by performing an imaginary time  time-evolving block decimation (TEBD)~\cite{Vidal:2004TEBD}, splitting $H_a=T+V$ into kinetic and coordinate-diagonal parts, and performing 
 second-order Suzuki-Trotter (Strang) imaginary-time steps,
\begin{equation}
 e^{-\Delta\tau H_a}~=~
 e^{-\Delta\tau T/2}e^{-\Delta\tau V}
 e^{-\Delta\tau T/2}+\mathcal O(\Delta\tau^3)~.
\end{equation}
All terms within $V$ commute before MPS compression. Local diagonal gates and swap-mediated same-species gates are followed by singular-value compression and normalisation. The production preparation reduces $\Delta\tau$ through the schedule $0.1,0.05,0.02,0.01$, with respective maximum iteration counts $20,30,40,40$ and a compression threshold $10^{-12}$. In the free control the two species are prepared independently by imaginary-time evolution, then interleaved and compressed. Energy stability supplies a stopping criterion; sensitivity to further preparation and the energy variance supply separate checks of vacuum accuracy.

The numerical goal is to construct and scatter a left- and  right-moving wavepacket of $\phi_1$. We construct the  packets in the normal modes of the reference free open chain. Writing $Q_\alpha=\sum_n(V_1)_{n\alpha}q_{1,n}$ and $P_\alpha=\sum_n(V_1)_{n\alpha}p_{1,n}$, define
\begin{equation}
 B_\eta^\dagger~=~\sum_\alpha f_{\eta,\alpha}
 \left(\sqrt{\frac{\omega_{1,\alpha}}2}Q_\alpha
 -\frac{iP_\alpha}{\sqrt{2\omega_{1,\alpha}}}\right)~,
\label{eq:method_packet_operator}
\end{equation}
where $\eta\equiv L,R$. The mode coefficients are then obtained by projecting the trial spatial profile
\begin{equation}
 g_\eta(n)~\propto~
 \exp\!\left[-\frac{(n-c_\eta)^2}{4\sigma^2}
                  +ik_\eta an\right]
\end{equation}
onto these modes, multiplying by a compact energy window with smooth cosine tapers, and normalising. 

From the same saved vacuum we then prepare four normalised states, namely
\begin{align}
 |\Psi_0(0)\rangle&~=~|\Omega_\lambda\rangle~,\nonumber\\
 |\Psi_\eta(0)\rangle&~\propto ~B_\eta^\dagger|\Omega_\lambda\rangle~,
 \qquad \eta~=~L,R,\nonumber\\
 |\Psi_{LR}(0)\rangle&~\propto~
 B_R^\dagger B_L^\dagger|\Omega_\lambda\rangle~.
\label{eq:method_four_states}
\end{align}
The packet operators are applied as MPOs, followed by compression at the chosen maximum bond dimension. 

\subsection*{Real-time evolution}
For our presented results, the four states in Eq.~\eqref{eq:method_four_states} are evolved under the same interacting Hamiltonian using one-site TDVP with a symmetric projector-splitting sweep~\cite{Haegeman:2015ezw}. At the variational level, the action of the TDVP is 
\begin{equation}
 i\partial_t|\Psi\rangle~=~
 \mathcal P_{T_\Psi\mathcal M}H_a|\Psi\rangle,
\end{equation} 
where $\mathcal P_{T_\Psi\mathcal M}$ projects onto the tangent space of the MPS manifold with the prepared bond ranks. Forward site-tensor evolution and backward bond-tensor evolution are combined in left-to-right and right-to-left half sweeps. The local Hermitian exponentials are evaluated with dense diagonalisation for small spaces and matrix-free Lanczos propagation otherwise, using $5\times10^{-14}$ for the  local tolerance~\cite{Park1986Lanczos,Hochbruck1997Krylov}.

For the evolution we use timesteps for the TDVP of $\Delta t=0.25$ up to $t=40$ for the principal scan (one advantage of TDVP being that larger timesteps continue to yield accurate results). One-site TDVP fixes each bond rank during evolution, with no real-time SVD truncation or explicit renormalisation. Consequently, the maximal bond dimension $\chi$ represents a preparation cap: increasing it only enlarges the real-time variational space if the prepared states actually acquire additional ranks. Time-step error and tangent-space projection error are considered as distinct sources of error; reducing $\Delta t$ tests the former, while changing the prepared ranks tests the latter. Norm and energy conservation are preserved to good accuracy in the TDVP method. 

\subsection*{Alternative approach: TEBD with non-interleaved scalars}

As an independent check of our numerical results, we employ an alternative tensor-network representation and time-evolution procedure, building on our previous work on qumode tensor networks~\cite{Abel:2025pxa}. Rather than interleaving the two scalar fields along the MPS, we associate a single tensor with each spatial lattice site, combining the local Hilbert spaces of the two scalar fields, 
\begin{equation}
    \mathcal{H}_n ~=~ \mathcal{H}_{1,n} \otimes \mathcal{H}_{2,n}~,
    \qquad
    \dim \mathcal{H}_n ~=~ d_1 d_2~.
\end{equation}
The many-body state is then represented as
\begin{equation}
    \vert \Psi \rangle ~=~ \sum_{\mathbf{s},\mathbf{r}} A_0^{s_0 r_0} \cdots A_{N-1}^{s_{N-1} r_{N-1}} \vert\mathbf{s},\mathbf{r}\rangle,
\end{equation}
where $s_n$ and $r_n$ label the local states of the two scalar fields at lattice site $n$. In this representation, the mixed quartic interaction acts locally on a single MPS tensor, whilst the spatial-gradient terms couple only neighbouring tensors. The lattice Hamiltonian in Eq.~\eqref{eq:method_lattice_H} can therefore be decomposed as
\begin{equation}
    H_a ~=~ H_{\mathrm{loc}} + H_{\mathrm{even}} + H_{\mathrm{odd}}~,
\end{equation}
where $H_{\mathrm{loc}}$ contains the on-site contributions and $H_{\mathrm{even}}$ and $H_{\mathrm{odd}}$ contain the nearest-neighbour contributions on alternating lattice bonds.  

The nearest-neighbour structure of the Hamiltonian in this tensor-network representation allows us to employ TEBD for the real-time evolution. In this picture, the time-evolution operator is approximated by a second-order Suzuki-Trotter (Strang) decomposition~\cite{Trotter:1959ytf, 10.1063/1.526596} into local one and two-site gates. Following the application of each two-site gate, the resulting tensor is decomposed using a singular-value decomposition, retaining singular values subject to a prescribed truncation criterion and maximum bond dimension $\chi$.

In contrast to the one-site TDVP implementation described above, the bond dimensions can therefore adapt dynamically during the evolution. The grouped representation avoids the need for \textsc{SWAP} gate operations at the expense of an increased local physical dimension. The two implementations consequently exhibit different numerical sensitivities, with TEBD introducing Trotterisation and real-time truncation errors, in contrast to the time-integration and projection errors of the one-site TDVP. Agreement between the two approaches provides an independent validation of the extracted scattering phases. Despite the differences in the tensor-network representation and time-evolution scheme, the two approaches yield scattering phases that agree to within small numerical discrepancies.

\subsection*{Overlap measurement and free-control calibration}

The dynamical phase that we are interested in, is measured from complex overlaps, rather than by assigning a phase to a local energy-density signal. To arrange this, first define freely propagated readout operators $B_\eta^\dagger(t)$ by replacing $f_{\eta,\alpha}$ in Eq.~\eqref{eq:method_packet_operator} with $f_{\eta,\alpha}e^{-i\omega_{1,\alpha}t}$. Acting on the same saved vacuum, these operators define un-normalised reference states $|\Phi_\eta(t)\rangle=B_\eta^\dagger(t)|\Omega_\lambda\rangle$ and $|\Phi_{LR}(t)\rangle=B_R^\dagger(t)B_L^\dagger(t)|\Omega_\lambda\rangle$.
We then perform the following contractions,
\begin{align}
G_0(t)&~=~\langle\Omega_\lambda|\Psi_0(t)\rangle~,\nonumber\\
 G_{\eta\xi}(t)&~=~\langle\Phi_\eta(t)|\Psi_\xi(t)\rangle~,\nonumber\\
 G_2(t)&~=~\langle\Phi_{LR}(t)|\Psi_{LR}(t)\rangle~,
\end{align}
and form
\begin{equation}
 R_\lambda(t)~=~
 \frac{G_2(t)G_0(t)}
 {G_{LL}(t)G_{RR}(t)+G_{LR}(t)G_{RL}(t)}~.
\label{eq:method_overlap_ratio}
\end{equation}
The vacuum overlap cancels the vacuum propagation phase, while the single-packet overlaps remove independent propagation and dressing phases. The second denominator term retains bosonic exchange between the non-orthogonal packet profiles. For these readout contractions, we apply the source MPOs without additional bond compression.

We repeat these four evolutions at $\lambda=0$, with the same lattice, local basis, packet profiles, preparation cap and real-time settings. Thus each calibrated result requires eight independent state evolutions. Writing
$\widehat R_\lambda(t)=R_\lambda(t)/R_\lambda(0)$, the estimator for the phase in the separated-packet elastic limit, that is $S_{\phi_1\phi_1\to\phi_1\phi_1}=e^{2i\delta_{11}}$, becomes 
\begin{equation}
 \delta_{11}^{\rm num}(t)~=~\frac12\operatorname{Arg}
 \left[\frac{\widehat R_\lambda(t)}{\widehat R_0(t)}\right]~,
\label{eq:method_calibrated_delta}
\end{equation}
where the phase is followed continuously from its initial value
$\delta_{11}^{\rm num}(0)=0$.
The initial-time division removes constant source factors, while the free control subtracts the residual phase produced by the matched numerical free propagation.  With this operational procedure, at finite time and finite packet width, the overlap ratio need
not have unit modulus, even for elastic scattering, because  
different momentum components of the incident packets acquire
different scattering phases. 

\subsection*{Residual dephasing effects}

After the packets separate, an elastic phase should settle within the chosen observation window before boundary reflections become relevant. However a linear drift in the phases can remain due to truncation: removing this effect is therefore a convergence diagnostic. Extended Data Fig.~\ref{fig:phase_bond_cap} compares the phase for different maximum bond dimensions, while Extended Data Fig.~\ref{fig:phase_late_drift} displays $\delta_{11}^{\rm num}(t)-\delta_{11}^{\rm num}(28)$ to blow-up the late-time variation. The $\chi=64$ curve uses the earlier $d=10$ basis, whereas the $\chi=32,100$ curves use the matched $d=6$ DVR. This comparison shows that $\chi=100$ is a sufficiently large bond dimension to remove most of this contribution to the dephasing.

Adopting this as our base bond dimension, we can assess the residual dephasing effects by varying the observation window, vacuum preparation, local dimension, and time step. Boundary contamination is monitored using the packet positions and the fraction of positive excess $\phi_1$ energy near the ends. Energy variance and mutual overlaps of separately evolved states provide further tests in addition to norm conservation. For the coupling scans in the main body of the paper, the quoted phase is take as the mean phase in the interval $32\leq t\leq40$, with the error bar in Fig.~\ref{fig:phase_coupling_borel} being half the range in that interval. This bar measures temporal variation only.

\FloatBarrier
\begingroup
  \edef\savedfigurecounter{\arabic{figure}}
  \captionsetup{hypcap=false}
\noindent
\begin{minipage}[t]{\linewidth}
\centering
\includegraphics[width=\linewidth]{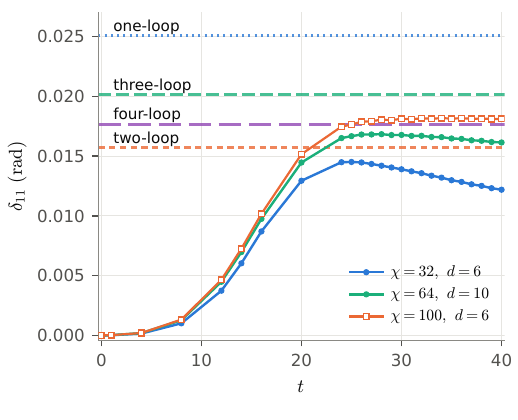}
\captionof{figure}{The effect of dephasing: the calibrated elastic phase $\delta_{11}(t)$ for $N=64$, $a=1$, reference masses $m_{\phi_1}=1$ and $m_{\phi_2}=1.5$, $\lambda=2$ and time step $\Delta t=0.25$ using TDVP. Solid curves show MPS evolution with maximum bond dimensions $\chi=32,64,100$. The $\chi=32,100$ curves use free-vacuum-matched $d=6$ DVR, while $\chi=64$ uses a $d=10$ DVR for comparison. Horizontal reference lines give the packet-averaged predictions up to four- loops, evaluated with lattice propagators and fixed reference masses.}
\label{fig:phase_bond_cap}
\end{minipage}
\par\medskip\noindent
\begin{minipage}[t]{.48\textwidth}
\centering
\includegraphics[width=\linewidth]{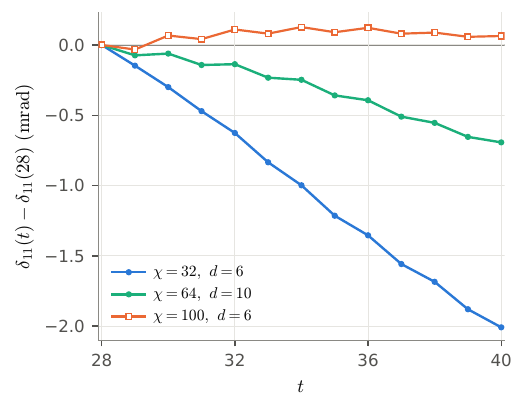}
\captionof{figure}{Late-time dephasing $\delta_{11}(t)-\delta_{11}(28)$ for the same collisions as in Extended Data Fig.~\ref{fig:phase_bond_cap}, in milliradians. Each curve is referenced to its own value at $t=28$. Local DVR bases are as in Extended Data Fig.~\ref{fig:phase_bond_cap}.}
\label{fig:phase_late_drift}
\end{minipage}

  \par
\endgroup
\FloatBarrier

\subsection*{Additional numerical sensitivity checks}

Additional systematic effects that must be mitigated for can arise from shifts in the prepared vacuum, the prepared source, the DVR, the fixed-rank projection, the finite lattice size or time integration. 
Therefore at $\lambda=0.25$ we supplement the production scan with stricter vacuum preparation and full-history representation and time-step comparisons, as summarised in Table~\ref{tab:phase-sensitivity}. Variational vacuum refinement with imaginary-time basis enrichment targets a directly contracted energy variance below $10^{-11}$. The $\Delta t=0.25$ and $0.125$ runs reuse identical initial tensors. The $d=8$ comparison retains the same packet profiles and cap $\chi=100$. A further $d=6$ test increases the source cap to $120$ with the exact improved vacuum tensors unchanged. The interacting and free pair states both gain ranks on 70 bonds and reach maximum rank $120$; single-packet states retain maximum rank $79$. 

\begin{table}[t]
\centering
\resizebox{\linewidth}{!}{\begin{tabular}{lr}
\toprule
Preparation and evolution & Mean $\delta_{11}$\\
\midrule
Original scan & $0.000365$\\ 
Refined vacuum, $d=6$, $\Delta t=0.25$ & $0.000356$\\
Same tensors, $d=6$, $\Delta t=0.125$ & $0.000357$\\
Refined vacuum, $d=8$, $\Delta t=0.125$ & $0.000353$\\
Same $d=6$ vacuum, $\chi=120$, $\Delta t=0.125$ & $0.000366$\\
Four-loop reference & $0.000375$\\
\bottomrule
\end{tabular}}
\caption{Numerical sensitivity of the elastic phase at $\lambda=0.25$.
Each MPS entry gives the mean over $32\leq t\leq40$.
The $d=8$ and $\chi=120$ runs are each compared with the refined
$d=6$, $\chi=100$, $\Delta t=0.125$ baseline.}
\label{tab:phase-sensitivity}
\end{table}

The controlled rank increase shifts the mean by $9.1291\times10^{-6}$ and reduces the late-time slope magnitude from $3.77\times10^{-7}$ to $3.45\times10^{-8}$. The temporal half-range at $\chi=120$ is $5.75\times10^{-7}$. For the rescaled plot in Fig.~\ref{fig:phase_coupling_rescaled}, we use this comparison to assign a bond-dimension sensitivity allowance. Taking the mean over the same window $32\leq t\leq40$ in each matched run gives $\overline\delta_{11}^{(100)}=3.57\times10^{-4}$ and $\overline\delta_{11}^{(120)}=3.66\times10^{-4}$. Using the unrounded means, we set
\begin{equation}
\begin{aligned}
\epsilon_\chi
&~=~\left|\overline\delta_{11}^{(120)}-\overline\delta_{11}^{(100)}\right| \quad \simeq ~9.1\times10^{-6}~,
\end{aligned}
\label{eq:chi_phase_allowance}
\end{equation}
and assume the same absolute allowance for the other positive couplings. The rescaled bars therefore have half-width $\epsilon_\chi/\lambda^2$; for example, $1.5\times10^{-4}$ at $\lambda=0.25$ and $9.1\times10^{-6}$ at $\lambda=1$. 
The bars do not incorporate temporal variation, vacuum, DVR, time-step or finite-volume effects. The temporal bars in Fig.~\ref{fig:phase_coupling_borel} are retained separately. The plotted central values remain those of the original $\chi=100$ production scan.

\subsection*{Aspects of perturbation theory}

To calculate $\delta_{11}$ perturbatively we require the dispersion relation on the lattice which is $\omega_i(k)^2=m_{\phi_i}^2+4\sin^2(ka/2)/a^2$. The amplitude relation corresponding to Eq.~\eqref{eq:S_amplitude_relation} uses the external flux $\mathcal F=4E_1E_2|v_1-v_2|$, with pole energies $E_i$ and group velocities $v_i$. The external pole, residue and flux corrections are expanded to the stated order in $\lambda$; internal reference masses are held fixed. 
The propagators used are the 
lattice derived expressions
\begin{equation}
D_i(\omega,k)
~=~
\frac{i}{
\omega^2-m_{\phi_i}^2
-\dfrac{4}{a^2}\sin^2\!\left(\frac{ka}{2}\right)
+i\epsilon 
}~,
\label{eq:lattice_propagator}
\end{equation}
with $i=1,2$, whilst the loop integrals are done using continuous momenta. 

We present the Feynman diagram contributions to $\phi_1\phi_1\to\phi_1\phi_1$ scattering up to four-loops. Blue and brown dashed propagators denote the two species, with each vertex contributing a factor $-i\lambda$. Normal ordering excludes same-vertex tadpoles; crossed external-leg permutations are implicit. 

We used Claude (Opus 5.5, Anthropic) and ChatGPT (GPT-6.1, OpenAI) as coding assistants during development and refactoring of the MPS code and in the numerical implementation of the loop integrals through four-loop order.

\tikzset{scalarone/.style={draw=blue,line width=.8pt,dash pattern=on 2.5pt off 2pt},
 scalartwo/.style={draw=brown,line width=.8pt,dash pattern=on 2.5pt off 2pt}}

\makeatletter
\setlength{\@dblfptop}{0pt}
\makeatother

\input{methods_loop_diagrams.tex}

\FloatBarrier
\clearpage
\end{document}